\documentclass[aps,pra,twocolumn,superscriptaddress,notitlepage]{revtex4-2}
\usepackage{CJK}
\usepackage{graphicx}
\usepackage{caption}
\usepackage{float}
\usepackage{amsmath}
\usepackage{amssymb}
\usepackage{url}
\usepackage{natbib}
\usepackage{subcaption}
\usepackage{overpic}
\usepackage{tikz}
\usepackage{amsmath}
 
\usepackage[colorlinks,
                   linkcolor=blue,
                   anchorcolor=blue,
                   citecolor=blue,
                   urlcolor=blue]
                  {hyperref}              
\begin{document}
\begin{CJK*}{UTF8}{gbsn}
\title{Ultralow Frequency Magnetic Comb Using Pulse Modulated Spin Maser: an Analytical Theory}

\author{Weiyu Wang}
\affiliation{National Time Service Center, Chinese Academy of Sciences, Xi'an 710600, China}
\affiliation{Hefei National Laboratory, Hefei 230088, China}
\affiliation{University of Chinese Academy of Sciences, Beijing 100049, China}

\author{Lan Wu}
\affiliation{National Time Service Center, Chinese Academy of Sciences, Xi'an 710600, China}
\affiliation{University of Chinese Academy of Sciences, Beijing 100049, China}

\author{Qingchang Li}
\affiliation{National Time Service Center, Chinese Academy of Sciences, Xi'an 710600, China}
\affiliation{University of Chinese Academy of Sciences, Beijing 100049, China}

\author{Erwei Li}
\affiliation{National Time Service Center, Chinese Academy of Sciences, Xi'an 710600, China}
\affiliation{University of Chinese Academy of Sciences, Beijing 100049, China}

\author{Qianjin Ma}
\affiliation{National Time Service Center, Chinese Academy of Sciences, Xi'an 710600, China}

\author{Shougang Zhang}
\affiliation{National Time Service Center, Chinese Academy of Sciences, Xi'an 710600, China}
\affiliation{Hefei National Laboratory, Hefei 230088, China}
\affiliation{University of Chinese Academy of Sciences, Beijing 100049, China}
\affiliation{Key Laboratory of Time Reference and Applications, Chinese Academy of Sciences, Xi’an 710600, China}

\author{Guobin Liu}
\email{liuguobin@ntsc.ac.cn}
\affiliation{National Time Service Center, Chinese Academy of Sciences, Xi'an 710600, China}
\affiliation{University of Chinese Academy of Sciences, Beijing 100049, China}
\affiliation{Key Laboratory of Time Reference and Applications, Chinese Academy of Sciences, Xi’an 710600, China}

\date{\today}
\begin{abstract}
We recently demonstrated a new experimental method of producing ultralow frequency magnetic comb based on pulse feedback spin maser. In this paper, an analytical theory model based on Bloch equation is presented to explain the observed comb spectra. Using rotating wave approximation, we obtained the explicit formulas describing the spectral distribution under various pulse parameters. The theoretical results agree well with the experimental data for both short and long duration pulses. The model will facilitate further improvement on the developed instrument and enhance its applications in precision measurement of magnetic fields. The theory can be extended to other spin masers with the similar artificial feedback mechanism, regardless of the specific types and frequency ranges.
\end{abstract}
\maketitle
\end{CJK*}

\captionsetup[subfloat]{
    font=bf, 
    justification=raggedright, 
    singlelinecheck=false, 
    width=0.8\textwidth, 
    position=top, 
    skip=0pt, 
    margin=5pt
}

\section{Introduction}
The concept of the optically pumped gas phase atomic spin maser was first proposed in 1957 \cite{PR1957DEHMELT} and the first nuclear spin maser \cite{APL1964Robinson, JPB1988Richards} was realized experimentally with $^3$He gas. Over the last several decades, advances in spin-exchange optical pumping masers \cite{PRL1994Chupp}, dual-species masers \cite{PRL1996Stoner, PRA1998Bear, PRL2000Bear, PRA2020Bevington, PRAppl2023GuoHong} and artificial feedback spin masers \cite{PLA2002Yoshimi, PLA2018Sato} have significantly improved the spin masers' performance including the degree of spin polarization, measurement time and frequency instability. Owing to their high frequency resolution and magnetic sensitivity, these spin masers have been widely used in fundamental physics such as charge conjugation, parity and time reversal symmetry tests \cite{PRL2000Bear}, atomic electric dipole moment measurements \cite{PRL2001Rosenberry}, dark matter searches \cite{NP2021DefectDarkMatter, SA2021FloquetMaser, NP2021PengXinhua, SA2022Bloch}, and practical applications such as high-precision magnetometry \cite{PRAppl2023Self}, nondestructive testing \cite{APL2019Bevington, PRA2020Bevington}.

Recently, we demonstrate experimentally a pulse feedback spin maser, which can generate high quality magnetic frequency comb with high resolution at ultralow frequency range. Although the Floquet maser can also produce similar magnetic frequency comb by applying modulation on the bias magnetic field \cite{SA2021FloquetMaser}, there are major differences between them. First, the comb creation of pulse feedback spin maser relies on a square wave modulation of the feedback magnetic field along the transverse direction, while the comb creation of Floquet maser relies on a sine wave modulation of the bias magnetic field along the longitudinal direction. In essence, the former is a modulation of the driving or excitation field, the latter is a modulation of the atomic energy levels. Secondly, the bias magnetic field is static while the feedback field is alternative. At last, while the Bessel-function-shape frequency comb distribution of the Floquet maser is easy to understand using the Floquet theorem, a comprehensive theoretical model for understanding the comb spectral shape of pulse feedback spin maser is still absent.

To address this issue, here we present a theoretical framework for understanding the comb spectra structure of the pulse feedback spin maser at varying parameters. Using the rotating wave approximation and Fluoqet theorem, we analytically derive the spectral distribution of the pulse feedback spin maser at its periodic steady state. We classify the different regimes of the magnetic frequency comb spectral distribution in terms of the ratio $\eta$ between the modulation pulse time and the spin relaxation time. The theoretical model predicts results in good agreement with the experimental results. With the presented model, the magnetic frequency comb spectra based on pulse feedback spin maser can be easily understood. 

\section{The Model}

\begin{figure}[htbp] 
\centering
\includegraphics[width=0.5\textwidth,trim=110 140 120 110,clip]{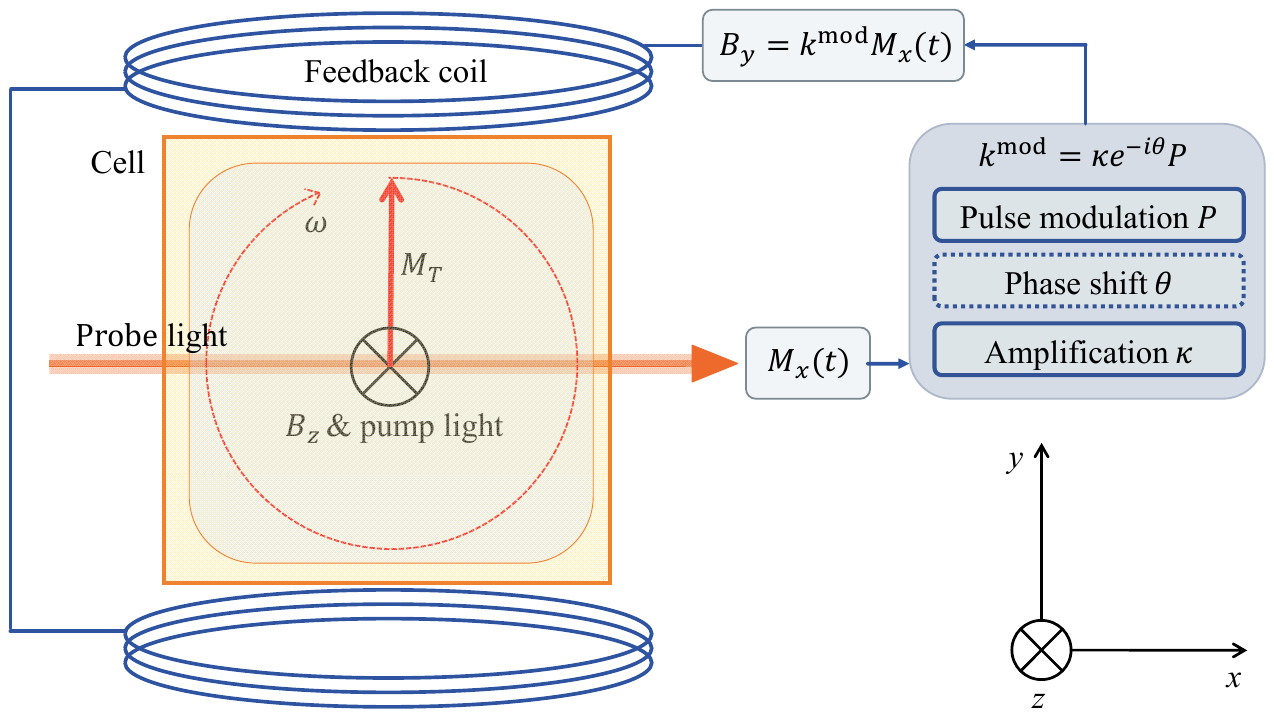}
\caption{Schematic diagram of an artificial feedback spin maser. In this work, we use a quadrature feedback configuration: detection in the $x$ direction and feedback in the $y$ direction. With a homemade circuit, the photodetected $M_x(t)$ signal is amplified by a factor of $\kappa$, phase shifted by $\theta$ and pulse modulated by an electronic switch, and finally sent to the feedback coil in the $y$ direction.}
\label{fig1}
\end{figure}

A typical Rb-Xe spin maser with artificial feedback is shown in Fig.~\ref{fig1}. The Rb-Xe hybrid spin gases are sealed in a vacuum glass cell, which is place at the center of an oven heated to 120 $^\text o$C. The pump light and the static magnetic field drive the spin magnetization precessing about the $z$ axis, whose transverse component in the $xy$ plane is denoted as $M_T$. A probe light propagating along the $x$ direction passes through the spin ensemble, providing access to the $x$-component of the magnetization, $M_x(t)$. Subsequently, this signal undergoes amplification, phase shift, and pulse modulation, after which it is injected into a feedback coil along the $y$ direction and produces an alternative field that interacts coherently with the original spins. It is worth to note that the masing species being modulated is the Xe nuclear spin ensemble, while the Rb electron spin ensemble serves as the media for preparing and probing the Xe spin polarization. We now introduce the theoretical formulation of the model.

Consider a general form of the magnetic field $\mathbf{B}=(B_x,B_y,B_z)$ where $B_z$ is a constant, thus the Bloch equation describing the spin magnetization can be written as 
\begin{subequations} \label{EQbloch}
\begin{align}
\dot{M}_x &= \gamma \left(M_y B_z - M_z B_y\right) - \frac{M_x}{T_2},   
\\ 
\dot{M}_y &= \gamma \left(M_z B_x - M_x B_z\right) - \frac{M_y}{T_2},   
\\ 
\dot{M}_z &= \gamma \left(M_x B_y - M_y B_x\right) + \frac{M_0 - M_z}{T_1}, 
\end{align} 
\end{subequations} 
where $\dot{\mathbf{M}}=(\dot{M}_x,\dot{M}_y,\dot{M}_z)$ is time derivative of the magnetization $\mathbf{M}$, $\gamma = -2\pi \times 11.78$ MHz/T is the gyromagnetic ratio of $^{129}$Xe, $M_0$ is the initial magnetization in $z$ axis, $T_1$ and $T_2$ are the longitudinal and transverse spin relaxation times, respectively.

To solve the above equation in an analytical way, we define the transverse spin magnetization $M_T = M_x + i M_y$ and the transverse magnetic field $B_T = B_x + i B_y$. Given that the transverse magnetization $M_T$ is a complex variable, it is convenient to introduce the rotating reference frame for evaluating the amplitude of $M_T$. Assuming the transverse magnetization precesses in the $xy$ plane with frequency $\omega$,  the amplitude in the rotating reference frame is given by $\tilde{M}_{T} = M_{T} e^{-i \int{\omega \mathrm{d}t}}$. Then we apply the quadrature feedback to the system: spin magnetization $M_x$ is detected, processed by the feedback circuit and applied as an excitation field in the $y$ direction, which is thus termed as the feedback field
\begin{equation} \label{EQBT}
B_y = k M_x, 
\end{equation} 
where feedback coefficient $k = \kappa e^{- i \theta}$ represents the joint contribution of the feedback amplification $\kappa$ and phase shift $\theta$. In the rotating frame, the overall transverse magnetic field is therefore expressed as
\begin{equation} \label{BTMT}
B_T = \frac{i k \tilde{M}_T \left(e^{-i \int{\omega \mathrm{d}t}} + e^{i \int{\omega \mathrm{d}t}}\right)}{2}.
\end{equation}
The above formula shows a close relation between the feedback field and the magnetization, which indicates possible nonlinear effects at large correlation coefficient. We will discuss it again in the next section.
Therefore, the transverse differential equation in Eq. ~(\ref{EQbloch}) can be rewritten in the rotating frame as 
\begin{subequations} \label{EQMT1}
\begin{align}
\dot{\tilde{M}}_T &= \dot{M}_T e^{-i \int{\omega \mathrm{d}t}} - i \omega M_{T} e^{-i \int{\omega \mathrm{d}t}} \notag 
\\
&= {\tilde{M}}_{T} \left[-\frac{1}{T_2} - i \left(\omega - \omega_0\right) \right] + i\gamma M_z B_{T} e^{-i \int{\omega \mathrm{d}t}}, \tag{4}
\end{align}
\end{subequations} 
where $\omega_0 = \gamma B_z$ is the Larmor precession frequency. Letting $\dot{\tilde{M}}_T=0$, the steady state solution of Eq.~(\ref{EQMT1}) gives the dynamics of spin maser under various driving field $B_T$ .

\section{Steady state solution of pulse feedback spin maser}

We now solve the Eq. ~(\ref{EQMT1}) under the condition of pulse modulated feedback field. Consider a rectangular pulse train with repetition period $T_\mathrm{rep}$, duty cycle $\alpha = \tau/T_\mathrm{rep}$, and unit amplitude, which can be expressed in piece-wise form as
\begin{equation} \label{EQpulse}
P(t) = 
\begin{cases}
1, ~& \text{high level,}
\\
0, ~& \text{low level,}
\end{cases}
\end{equation}
where high-level interval is $m T_\mathrm{rep} < t \leq \left(m + \alpha \right) T_\mathrm{rep}$, low-level interval is $\left(m + \alpha \right) T_\mathrm{rep} < t \leq \left(m + 1 \right) T_\mathrm{rep}$ and $m \in \mathbb{N}$.
The overall pulse feedback coefficient can be described as $k P(t)= \kappa e^{-i \theta} P(t)$. In view of the fact that the influence of the phase shift $\theta$ has been extensively investigated in previous studies \cite{PLA2002Yoshimi, JMR2017GuoHong, PRAppl2023Self, PRA2025Nonlinear, CP2025TC}, we fix $\theta$ to a constant value and retain only the amplification $\kappa$ in the following analysis to reduce the computational complexity. In particular, if $\theta$ is taken into account, the steady-state solution acquires an additional frequency-shift term, namely $\omega_\theta = \pm \frac{\tan \theta}{T_2}$ (or $\pm \frac{\cot \theta}{T_2}$, depending on the particular feedback configuration). While this frequency-shift term may be significant in other nonlinear studies, ignoring it or fixing it at a particular value $\theta = \theta_0$ does not affect the subsequent analysis of the spectral distribution in our model. Thus, the feedback coefficient becomes to $k^\mathrm{mod} = k P(t) = \kappa P(t)$. Consequently, the feedback magnetic field is  
\begin{equation} \label{EQBTpulse}
B_T^\mathrm{mod} = 
\begin{cases}
i \frac{\kappa}{2} \tilde{M}_T \left(e^{-i \int{\omega \mathrm{d}t}} + e^{i \int{\omega \mathrm{d}t}}\right), ~& \text{high level,}
\\
0, ~& \text{low level.}
\end{cases}
\end{equation}

By replacing the $B_T$ with the modulated driving field $B_T^\mathrm{mod}$, the evolution equation of transverse magnetization Eq.~(\ref{EQMT1}) takes the new form
\begin{equation} \label{EQMT2}
\dot{\tilde{M}}_T = \tilde{M}_T \left[-\frac{1}{T_2} - i \left(\omega - \omega_0\right) \right] + i\gamma M_z B^\mathrm{mod}_T e^{-i \int{\omega \mathrm{d}t}}.
\end{equation} 

During the high level of pulse modulated feedback field, high frequency spin oscillations with $e^{-i 2\int{\omega \mathrm{d}t}}$ term emerges. We apply the rotating-wave approximation and the slowly-varying-amplitude assumption to average out it.
The approximation is valid only under the conditions of near-resonance $\omega \approx \omega_0$ and weak coupling $|\gamma \kappa M_z| \ll \omega$. The first means that the response frequency $\omega$ should be approximately equal to Larmor frequency $\omega_0$ and the second means that the feedback field $B_y$ is relatively small compared to the static magnetic field $B_z$. 

The weak coupling condition means that the spin-feedback field interaction is smaller than the spin-static field interaction. This condition is critical for successful operation of spin masers (both continuous and pulse feedback spin masers). Defining the coupling factor as the magnitude ratio of feedback field to static field, i.e. $\kappa' = \frac{B_y}{B_z} = \frac{k M_x}{B_z} \sim  \kappa \frac{M_x}{B_z}$. Based on the three fundamental facts of spin  maser dynamics--1) the transverse and longitudinal spin magnetization are on the same order of magnitude, i.e. $M_x \sim M_z \le M_0$, with $M_0$ the initial spin magnetization, 2) the initial spin magnetization is always much smaller than the static magnetic field which keeps the spins aligned, i.e. $M_0 \ll B_z$, and 3) keeping the feedback amplification $\kappa \le 1$ is necessary for spin maser being away from its nonlinear regime \cite{PRA2025Nonlinear}, we easily get $|\kappa'| \ll 1$. As long as the near-resonance condition holds, i.e. $\omega \approx \omega_0 = \gamma B_z$, the previous weak coupling condition of $|\gamma \kappa M_z| \ll \omega$ is equivalent to the present weak coupling condition $|\kappa'| \ll 1$. On the other hand, if $B_y$ approaches or exceeds $B_z$, the rotating-wave approximation ceases to be valid, the analytical steady state solution is impossible anymore in this case. Numerical methods shows that the spin oscillation mode will differ significantly from the normal Larmor precession and various nonlinear effects emerges \cite{PRA2014RWA, PRB2016RWA, PRA2017RWA, SB2024RWA, PRA2025Nonlinear}. When the feedback field $B_y$ is too small, self-sustained oscillation cannot be guaranteed \cite{PRAppl2023Self}. The experimental results in our previous work \cite{2026PulseModComb} demonstrate that the appropriate feedback field for generating a good magnetic frequency comb falls within a certain range, which agrees also well with the present theoretical predictions. 

With the above requirement $\omega \approx \omega_0 \gg |\gamma \kappa M_z|$ satisfied, it follows that
\begin{subequations} \label{EQMT3}
\begin{align}
\dot{\tilde{M}}_T^\mathrm{high} &= \tilde{M}_{T} \left[-\frac{1}{T_2} - i \left(\omega - \omega_0\right) - \frac{\gamma M_z \kappa}{2} \right], 
\\
\dot{\tilde{M}}_T^\mathrm{low} &= \tilde{M}_{T} \left[-\frac{1}{T_2} - i \left(\omega - \omega_0\right) \right].
\end{align}
\end{subequations}

For convenience, we define the complex periodic driving rate as 
\begin{equation} \label{EQxi}
\xi = 
\begin{cases}
\lambda = -\frac{1}{T_2} - i \left(\omega - \omega_0\right) - \frac{\gamma M_z \kappa}{2}, ~& \text{high level,}
\\
\mu = -\frac{1}{T_2} - i \left(\omega - \omega_0\right), ~& \text{low level,} 
\end{cases}
\end{equation} 
which simplifies the Eq.~(\ref{EQMT3}) to 
\begin{equation} \label{EQMT4}
\dot{\tilde{M}}_T = \xi \tilde{M}_T.
\end{equation}  
Integrating Eq.~(\ref{EQMT4}) over one pulse period as $\int_{\tilde{M}_T (t)}^{\tilde{M}_T (t + T_\mathrm{rep})}{\frac{1}{\tilde{M}_T} \mathrm{d}\tilde{M}_T} =  \int_{t}^{t + T_\mathrm{rep}}{\xi \mathrm{d}t}$, we get
\begin{equation} \label{EQint}
\ln \frac{\tilde{M}_T (t + T_\mathrm{rep})}{\tilde{M}_T (t)} = \lambda \alpha T_\mathrm{rep} + \mu \left(1 - \alpha\right) T_\mathrm{rep},
\end{equation}
where $\tilde{M}_T (t)$ and $\tilde{M}_T (t + T_\mathrm{rep})$ refer to the initial state and the final state of spin maser at steady state. It is reasonable to consider the following two facts--1) the amplitude of the spin maser oscillation envelope shall be continuous once the feedback field strength is fixed, 2) once the feedback phase shift $\theta$ is determined, the frequency shift between the high and low levels (i.e., during the feedback and relaxation intervals) is accordingly fixed to $\omega_\theta$, which also determines the phase accumulated during one pulse period $\phi$. Therefore, we realize that
\begin{equation} \label{Phasejump} 
\frac{\tilde{M}_T (t + T_\mathrm{rep})}{\tilde{M}_T (t)} = e^{i (2\pi n + \phi)},~n\in\mathbb{Z},
\end{equation}
where $\phi$ falls within the range $[0, 2\pi)$. Substituting Eq.~(\ref{Phasejump}) into Eq.~(\ref{EQint}), we obtain
\begin{equation} \label{Phasefactor}
i (2 \pi n + \phi)=\lambda \alpha T_\mathrm{rep} + \mu (1-\alpha) T_\mathrm{rep}.
\end{equation} 
Separating the real and imaginary parts of Eq.~(\ref{Phasefactor}), we have the solution
\begin{subequations} \label{solution}
\begin{align}
\omega &= \omega_0 - n \omega_r -\frac{\phi}{T_\mathrm{rep}},
\\
M_z &= -\frac{2}{\gamma \alpha \kappa T_2},
\end{align}
\end{subequations}
where $\omega_r=2 \pi/T_\mathrm{rep}$ represents the spacing frequency between two neighboring comb lines and $\frac{\phi}{T_\mathrm{rep}}$ is a fixed frequency shift due to the high-low level switch. Specifically, the phase accumulated during one pulse period is given by
\begin{equation} \label{PhasePhi1} 
\phi = \mathrm{mod}[\alpha \omega_H T_\mathrm{rep} + (1 - \alpha) \omega_L T_\mathrm{rep} + \phi_\mathrm{HL} + \phi_\mathrm{LH},2\pi],
\end{equation}
where mod is the modulo operator, $\omega_H = \omega_0 + \omega_\theta$ is the frequency during the high-level interval and $\omega_L = \omega_0$ is the frequency during the low-level interval; $\phi_\mathrm{HL}$ and $\phi_\mathrm{LH}$ refer to the phase jumps during the high-to-low switch and the low-to-high switch in the modulation pulse. The phase jumps shall be equal in magnitude but opposite in sign, so their sum vanishes. Besides, considering that the preceding discussion of $\tilde{M}_T$ is carried out in the transformed reference frame, we need to substract a reference term $\omega_L T_\mathrm{rep}$ from Eq.~(\ref{PhasePhi1}). Thus we get
\begin{equation} \label{PhasePhi2} 
\phi = \mathrm{mod}[\alpha (\omega_H - \omega_L) T_\mathrm{rep},2\pi] = \mathrm{mod}(\alpha \omega_\theta T_\mathrm{rep},2\pi),
\end{equation}
which indicates a frequency shift $\frac{\phi}{T_\mathrm{rep}} = \alpha \omega_\theta$, proportional to and smaller than
$\omega_\theta = \pm \frac{\tan\theta}{T_2} (\pm \frac{\cot\theta}{T_2})$ in general.

To this end, we have derived the frequency distribution of pulse feedback spin maser as a function of the pulse repetition time and the longitudinal spin magnetization as a function of the nuclear spin gyromagnetic ratio, spin coherence time and pulse duty cycle and feedback strength. The calculation demonstrates how the pulse modulation generates a frequency comb whose line spacing is determined by the repetition period. 
 
\section{Spectral analysis on various pulse parameters}

In this section, we try to analyze the strength of the comb lines over the discrete frequency range determined by Eq.~(\ref{solution}), i.e. the spectral distribution of magnetic frequency comb as a function of various parameters including spin property and pulse characteristics. By directly solving Eq.~(\ref{EQMT4}), we get the expression for $\tilde{M}_T$ over one period as
\begin{equation} \label{solutionMT}
\tilde{M}_T(t)= 
\begin{cases}
C e^{\lambda t}, ~& 0 \leq t \leq \alpha T_\mathrm{rep}, 
\\
C e^{(\lambda - \mu)\alpha T_\mathrm{rep}} e^{\mu t}, ~& \alpha T_\mathrm{rep} \leq t \leq T_\mathrm{rep}, 
\end{cases}
\end{equation}
where $C=\tilde{M}_T (0)$ is the initial transverse spin magnetization. For simplicity, we set $C = 1$. The Fourier transform then leads to the frequency domain
\begin{subequations} \label{FFT}
\begin{align}
S(\Omega) &= \mathcal{F}\left[\tilde{M}_T(t)\right] 
\\
&= 2\pi \sum_{n'}{X_{n'} \delta(\Omega - n' \omega_r)},
\end{align}
\end{subequations} 

where $\delta$ is the Dirac function and the Fourier coefficient $X_{n'} = \frac{1}{T_\mathrm{rep}} \int_{0}^{T_\mathrm{rep}}{\tilde{M}_T(t) e^{-i n' \omega_r t} \mathrm{d}t}$ can be expressed as Eq.~(\ref{int}) with the integral terms from high-level interval $I_1$ and low-level interval $I_2$. 
\begin{subequations} \label{int}
\begin{align}
X_{n'} &= \frac{I_1 + I_2}{T_\mathrm{rep}},
\\
I_1 &= \frac{e^{(\lambda - i n' \omega_r) \alpha T_\mathrm{rep}} - 1}{\lambda - i n' \omega_r},
\\
I_2 &= \frac{e^{(\mu - i n' \omega_r) (1 - \alpha) T_\mathrm{rep}} - 1}{\mu - i n' \omega_r} e^{(\lambda - i n' \omega_r) \alpha T_\mathrm{rep}}.
\end{align}
\end{subequations} 

Subsequently, we define $\eta = T_\mathrm{rep}/T_2$ and $N = n' - n$. $\eta$ can be regarded as spin-modulation coupling factor, which measures the pulse duration in terms of the spin coherence time and determines in a significant way the spectral distribution of the magnetic frequency comb as will be shown later in this section. $N$ denotes the detuning order of the comb line relative to the $n$th-order comb line. For simplicity, we take the $n = 0$ comb line as the reference. In this case, the Fourier index $n'$ is equivalent to the detuning order $N$, which means $X_{n'}$ can be replaced by $X_N$ after substituting Eq.~(\ref{EQxi}) and Eq.~(\ref{solution}) to Eq.~(\ref{int}). That is, by setting $N \neq 0$, the amplitude of the $N$th-order comb line relative to the 0th-order one is obtained directly from the expression of $X_N$; conversely, taking $N = 0$ yields the amplitude of the 0th-order line. For the amplitude spectrum, it is necessary to reduce $X_N$ to a common denominator and then take the modulus as Eq.~(\ref{XN})
\begin{equation} \label{XN}
X_{N} = \frac{\left|-\eta - i \Delta + \frac{\eta}{\alpha} e^{(1 - \alpha) \eta -i \alpha \Delta} - \left(\frac{1 - \alpha}{\alpha} \eta - i \Delta \right) e^{-i \Delta}\right|}{|\frac{1 - \alpha}{\alpha} \eta - i \Delta| |\eta + i \Delta|},
\end{equation}
where $\Delta = 2\pi N -\phi$. Given that $e^{i \Delta} = e^{-i \phi}$, $\Delta$ can be treated as a generalized phase detuning.

Now we derive and analyze the spectral distribution of the magnetic frequency comb for a specific duty cycle value $\alpha = 0.5$, which means a square pulse modulation and was used throughout our experiments. Eq.~(\ref{XN}) is now rewritten as 
\begin{equation} \label{alpha0.5}
X_{N} = \frac{\left|2\eta e^{i \phi / 2} \left(e^{-i \pi N} e^{\eta/2} - \cos\frac{\phi}{2}\right) + i \Delta \left(e^{i \phi} - 1\right)\right|}{\eta^2 + \Delta^2}.
\end{equation}
The first term in the numerator vanishes for $\eta=0$ and shows a unique parity-dependence on $N$ at small enough $\eta$ as will be discussed soon later. The second term in the numerator vanishes only at $\phi = 0$. It is thus named as the detuning term. Eq.~(\ref{alpha0.5}) indicates the spectral shape of the magnetic frequency comb is mainly determined by pulse maser coupling factor $\eta$ and phase $\phi$. Now we consider two limiting regimes in detail.

\begin{figure*}[htbp] 
\centering
\includegraphics[width=1\textwidth,trim=110 25 50 50,clip]{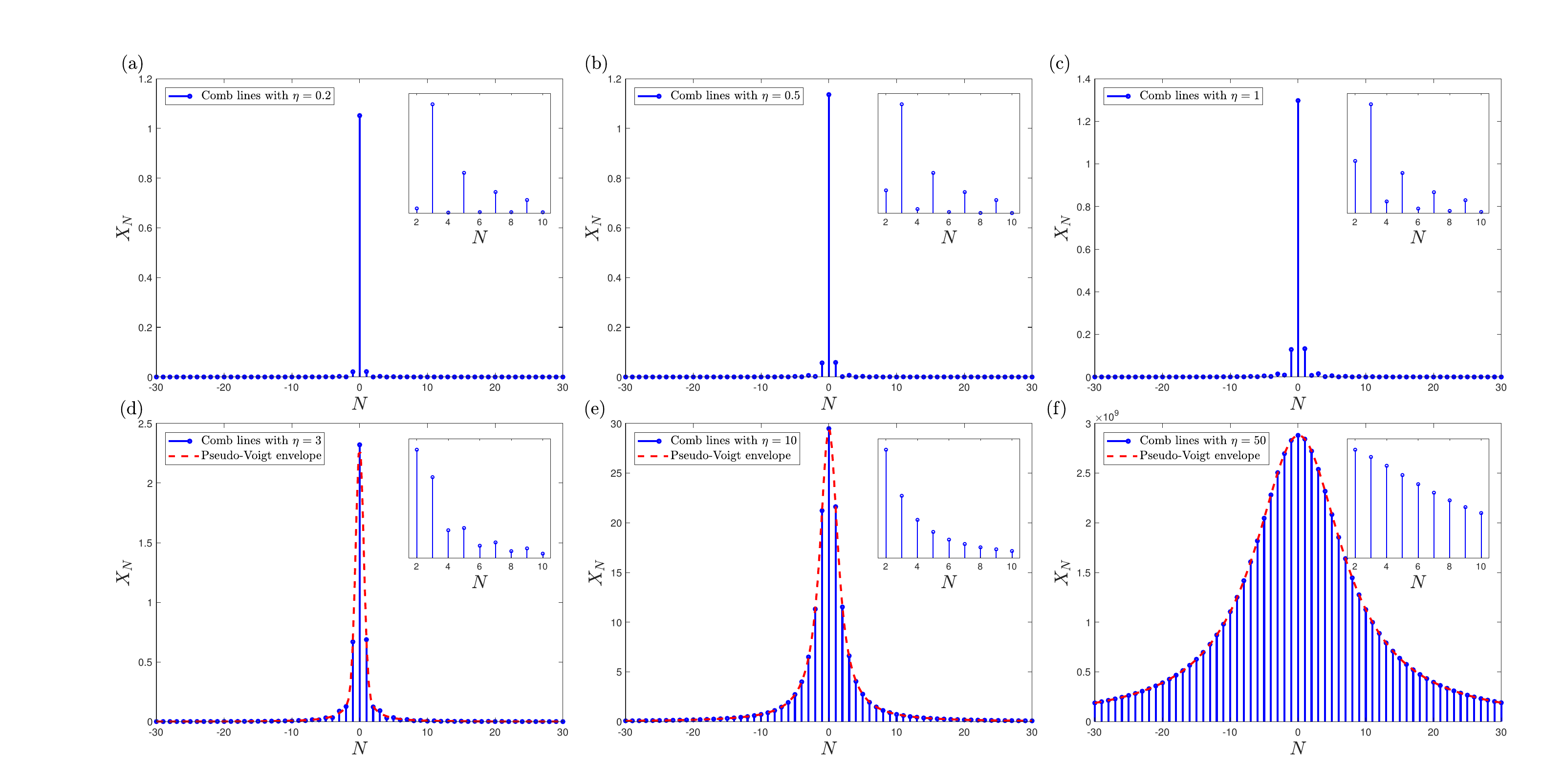}
\caption{Comb spectral distribution under different pulse duration $\eta$. In all subplots, the solid blue comb lines are given according to the Eq.~(\ref{alpha0.5}) by  setting $\phi = \mathrm{mod} (0.01 \eta,2\pi)$. Each subplot shows the enlarged view of the comb lines with orders $N \in [2,10]$ in the upper-right inset. Subplots (a-c) and (d-f) show the spectra for \textbf{Regime I}-short pulse and \textbf{Regime II}-long pulse feedback spin masers, respectively. In the subplots (d-f), the dashed red lines are the fitting curve according to the pseudo-Voigt function in Eq.~(\ref{GLS}).}
\label{figXN}
\end{figure*}

\textbf{Regime I}: the repetition period is smaller than the relaxation time, $\eta = T_\mathrm{rep}/T_2 \le 1$.
We firstly suppose the phase accumulated during one pulse period takes a special value $\phi = 0$, the spectral distribution becomes  
\begin{equation} \label{phi0}
X_{N} = \frac{\left|\eta \left(e^{-i \pi N} - 1\right)\right|}{2\pi^2 N^2} \sim  \frac{1}{N^2}.
\end{equation}
where the spectral strength of comb lines decays quadratically with $N$ and the even-order comb lines decay more quickly because of the parity-sensitive term $e^{-i \pi N}$. 

However, as discussed previously, the phase is nonzero in general, i.e. $\phi = \mathrm{mod}(\frac{\pm\tan\theta}{2} \eta,2\pi)$ (or $\mathrm{mod}(\frac{\pm\cot\theta}{2} \eta,2\pi)$) according to Eq.~(\ref{PhasePhi2}) and the definition of $\eta$. It is a common sense that the phase shift $\theta$ shall be a small quantity to avoid the nonlinear dynamics and make the artificial feedback spin maser working in a small frequency shift regime \cite{PLA2002Yoshimi, JMR2017GuoHong, PRAppl2023Self, PRA2025Nonlinear, CP2025TC}. It means $|\tan\theta|$($|\cot\theta|$) $\ll 1$ and thus $\phi \ll 1$. We will use this point for the following analysis on comb spectral distribution and show that the theoretical results agree well with the experimental results. 

The small nonzero phase $\phi$ makes the phase detuning term the first order small quantity and the parity-sensitive term a higher order small quantity given $\eta \le 1$. The spectral distribution is thus reduced asymptotically to
\begin{equation} \label{XN_1/N}
X_{N} = \left|\frac{e^{i \phi} - 1}{\Delta}\right| \sim \frac{1}{N}.
\end{equation}
In brief summary, for short pulse modulation $\eta \le 1$, the spectral strength decays with comb line number $N$ by power law, and the smaller the $\eta$, the higher order the power series. Specifically, the even-order comb lines decays faster than the odd-order comb lines, as shown in Fig.~\ref{figXN}(a-c).

\textbf{Regime II}: when the repetition period increases considerably longer than the spin coherence time, i.e. $\eta = T_\mathrm{rep}/T_2 \ge 1$, the spectral distribution changes significantly. As $\eta$ increases in Eq.~(\ref{alpha0.5}), the first term in the numerator will be mainly dominated by $e^{\eta/2}$ and the parity-sensitive term $e^{-i \pi N}$ becomes less important in determining the spectral distribution. The spectral distribution of Eq.~(\ref{alpha0.5}) can be reduced to
\begin{equation} \label{XN2}
X_N = \frac{|2\eta e^{(\eta + i \phi)/2}| \left[1 -\frac{e^{-\eta/2} \sin(\phi/2)}{\eta} \Delta\right]}{\eta^2 + \Delta^2}.
\end{equation}
Since $\frac{e^{-\eta/2} \sin(\phi/2)}{\eta} \Delta$ decreases exponentially with $\eta$, the term $1 - \frac{e^{-\eta/2} \sin(\phi/2)}{\eta} \Delta$ can be expanded in a Maclaurin series up to quadratic order in $N$ and then completed into a square, therefore we get a mixed Gaussian-Lorentzian spectral distribution 
\begin{subequations}  \label{GLP}
\begin{align}
X_N &= |2\eta e^{(\eta + 1 + i \phi)/2}| G(N) L(N),
\\
G(N) &= \exp\{-\frac{[N - \frac{\phi \sin(\phi/2) - \eta e^{\eta/2}}{2\pi \sin(\phi/2)}]^2}{2 [\frac{\eta e^{\eta/2}}{2\pi \sin(\phi/2)}]^2}\}
\\
L(N) &= \frac{1}{\eta^2 + \Delta^2}.
\end{align}
\end{subequations}

Dividing the comb spectra into central and wing areas, the dominant term of $X_N$ tends to be different. In particular, the spectral distribution is primarily determined by the Gaussian function in the central area, while the Lorentzian function becomes dominant in the wing area. Thus, we can replace the approximation in Eq.~(\ref{GLP}) by a pseudo-Voigt function
\begin{equation} \label{GLS}
X_N \sim r L(N) + \left(1 - r\right) G(N),
\end{equation}
where $r$ represents the Lorentzian weight and $(1 - r)$ represents the Gaussian weight. This simple approximation agrees well with the accurate model given by Eq.~(\ref{alpha0.5}), as shown in Fig.~\ref{figXN}(d-f).

\begin{figure}[htbp] 
\centering
\includegraphics[width=0.5\textwidth,trim=0 20 0 15,clip]{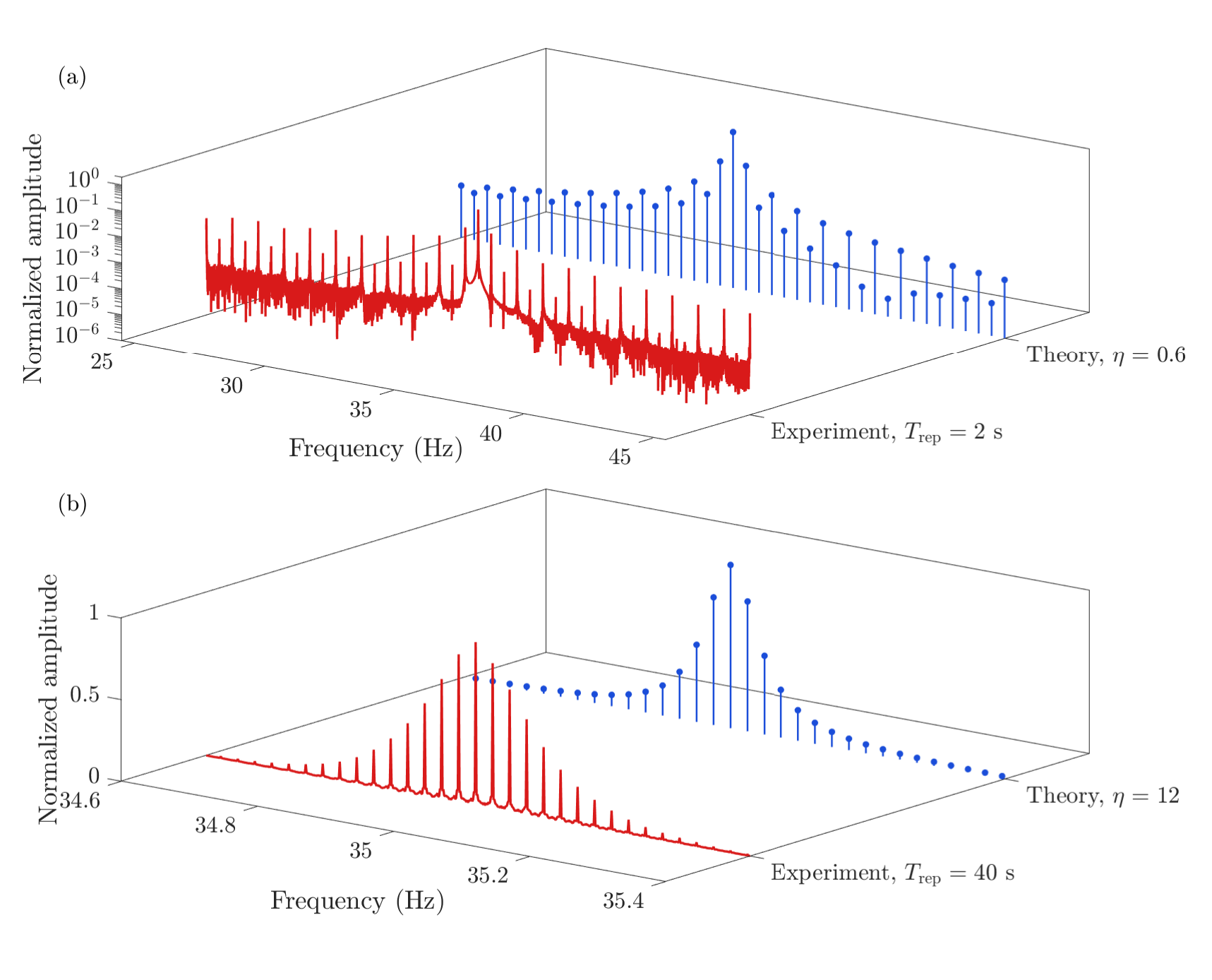} \label{experiment1}
\caption{Comparison between theory and experiment. (a) Short pulse duration, experimental comb with $T_\mathrm{rep} = 2$ s and theoretical comb with $\eta = 0.6$. (b) Long pulse duration, experimental comb with $T_\mathrm{rep} = 40$ s and theoretical comb with $\eta = 12$.}
\label{experiment}
\end{figure}

Specifically, we compare the theoretical model with our recent experiment \cite{2026PulseModComb}, the results are shown in Fig.~\ref{experiment}. In Fig.~\ref{experiment}(a), experimental data done with a short pulse modulation $T_\mathrm{rep}=2$ s is compared with theoretical results with small $\eta=0.6$. Logrithmic scale vertical axis is used to magnify the details. One can clearly notice that the theory agrees well with experiment, especially the power law decaying, parity sensitive feature and the asymmetric distribution about the central comb line. In Fig.~\ref{experiment}(b), the experimental data with long pulse modulation also agree qualitatively with the theory with large $\eta$ parameter. However, we have to admit there is still little disagreement between the analytical theory and experiment. For example, the spin coherence time measured in experiment is about 5 seconds, according to the definition in the present theory, $\eta \simeq 8$, while theory gives the same results at $\eta=12$ as shown in Fig.~\ref{experiment}(b). This is probably due to the mismatch of other parameters in the spin maser system, such as the strength $\kappa$ and phase shift $\theta$ of the artificial feedback field, which can hardly be measured with good accuracy in experiment. 

It's also worth to note that we reported in experiment a regime III, where the comb spectra do not agree very well with the prediction of present theory for even longer pulse duration \cite{2026PulseModComb} (Fig.~2(b), the bottom sub-figure). The reason the theory fails here because that we have assumed a single periodic steady state solution in Eq.~(\ref{solutionMT}), which relies on a balance or symmetry between the high level driving rate $\lambda$ and the low level driving rate $\mu$ in Eq.~(\ref{EQxi}). This balance or symmetry can be easily broken when the pulse duration increases even longer, where multiple spin echoes emerges at the high level time in one pulse duration. These spin echoes represent potentially different steady state solutions and oscillation modes in the frequency domain, which are getting closer to each other as the pulse duration increases. In this case, the neighboring comb modes will interfere with each other--some of them decrease due to destructive interference while others increase due to constructive interference, which lead the strange comb spectra in \cite{2026PulseModComb}. The present model does not consider these effects and thus can not predict the observed phenomena of regime III in experiment. Despite the limitation to explain these effects, the present analytical theory is still a good model in terms of its ability to describe the general trend and minor details of comb spectra with growing pulse duration. 

\section{Conclusion}
In conclusion, we analytically derived the periodic steady state solutions of a pulse feedback spin maser by solving the Bloch equation under rotating wave approximation. The explicit expression of magnetic frequency comb spectra is presented and agrees well with the experimental data for both short and long pulse duration. Although disagreement exists at extreme long pulse duration due to known reasons, the model in general presents us a good understanding of the recently demonstrated ultralow frequency magnetic comb spectra. This will facilitate further improvement on the developed instrument and enhance its applications in precision measurement of magnetic fields. In principle, the theory can be extended to other spin masers with the similar artificial feedback mechanism, regardless of their specific types and frequency ranges.

The authors would like to appreciate the financial support by the Chinese Academy of Sciences under grant number E209YC1101.


\begin{thebibliography}{26}%
\makeatletter
\providecommand \@ifxundefined [1]{%
 \@ifx{#1\undefined}
}%
\providecommand \@ifnum [1]{%
 \ifnum #1\expandafter \@firstoftwo
 \else \expandafter \@secondoftwo
 \fi
}%
\providecommand \@ifx [1]{%
 \ifx #1\expandafter \@firstoftwo
 \else \expandafter \@secondoftwo
 \fi
}%
\providecommand \natexlab [1]{#1}%
\providecommand \enquote  [1]{``#1''}%
\providecommand \bibnamefont  [1]{#1}%
\providecommand \bibfnamefont [1]{#1}%
\providecommand \citenamefont [1]{#1}%
\providecommand \href@noop [0]{\@secondoftwo}%
\providecommand \href [0]{\begingroup \@sanitize@url \@href}%
\providecommand \@href[1]{\@@startlink{#1}\@@href}%
\providecommand \@@href[1]{\endgroup#1\@@endlink}%
\providecommand \@sanitize@url [0]{\catcode `\\12\catcode `\$12\catcode
  `\&12\catcode `\#12\catcode `\^12\catcode `\_12\catcode `\%12\relax}%
\providecommand \@@startlink[1]{}%
\providecommand \@@endlink[0]{}%
\providecommand \url  [0]{\begingroup\@sanitize@url \@url }%
\providecommand \@url [1]{\endgroup\@href {#1}{\urlprefix }}%
\providecommand \urlprefix  [0]{URL }%
\providecommand \Eprint [0]{\href }%
\providecommand \doibase [0]{https://doi.org/}%
\providecommand \selectlanguage [0]{\@gobble}%
\providecommand \bibinfo  [0]{\@secondoftwo}%
\providecommand \bibfield  [0]{\@secondoftwo}%
\providecommand \translation [1]{[#1]}%
\providecommand \BibitemOpen [0]{}%
\providecommand \bibitemStop [0]{}%
\providecommand \bibitemNoStop [0]{.\EOS\space}%
\providecommand \EOS [0]{\spacefactor3000\relax}%
\providecommand \BibitemShut  [1]{\csname bibitem#1\endcsname}%
\let\auto@bib@innerbib\@empty
\bibitem [{\citenamefont {DEHMELT}(1957)}]{PR1957DEHMELT}%
  \BibitemOpen
  \bibfield  {author} {\bibinfo {author} {\bibfnamefont {H.}~\bibnamefont
  {DEHMELT}},\ }\bibfield  {title} {\bibinfo {title} {Modulation of a light
  beam by precessing absorbing atoms},\ }\href
  {https://doi.org/10.1103/PhysRev.105.1924} {\bibfield  {journal} {\bibinfo
  {journal} {PHYSICAL REVIEW}\ }\textbf {\bibinfo {volume} {105}},\ \bibinfo
  {pages} {1924} (\bibinfo {year} {1957})}\BibitemShut {NoStop}%
\bibitem [{\citenamefont {ROBINSON}\ and\ \citenamefont
  {MYINT}(1964)}]{APL1964Robinson}%
  \BibitemOpen
  \bibfield  {author} {\bibinfo {author} {\bibfnamefont {H.}~\bibnamefont
  {ROBINSON}}\ and\ \bibinfo {author} {\bibfnamefont {T.}~\bibnamefont
  {MYINT}},\ }\bibfield  {title} {\bibinfo {title} {3he nuclear zeeman maser (
  high resolution nmr spectroscopy e/t )},\ }\href
  {https://doi.org/10.1063/1.1723610} {\bibfield  {journal} {\bibinfo
  {journal} {APPLIED PHYSICS LETTERS}\ }\textbf {\bibinfo {volume} {5}},\
  \bibinfo {pages} {116} (\bibinfo {year} {1964})}\BibitemShut {NoStop}%
\bibitem [{\citenamefont {RICHARDS}\ \emph {et~al.}(1988)\citenamefont
  {RICHARDS}, \citenamefont {COWAN}, \citenamefont {SECCA},\ and\ \citenamefont
  {MACHIN}}]{JPB1988Richards}%
  \BibitemOpen
  \bibfield  {author} {\bibinfo {author} {\bibfnamefont {M.}~\bibnamefont
  {RICHARDS}}, \bibinfo {author} {\bibfnamefont {B.}~\bibnamefont {COWAN}},
  \bibinfo {author} {\bibfnamefont {M.}~\bibnamefont {SECCA}},\ and\ \bibinfo
  {author} {\bibfnamefont {K.}~\bibnamefont {MACHIN}},\ }\bibfield  {title}
  {\bibinfo {title} {The he-3 nuclear zeeman maser},\ }\href
  {https://doi.org/10.1088/0953-4075/21/4/019} {\bibfield  {journal} {\bibinfo
  {journal} {JOURNAL OF PHYSICS B-ATOMIC MOLECULAR AND OPTICAL PHYSICS}\
  }\textbf {\bibinfo {volume} {21}},\ \bibinfo {pages} {665} (\bibinfo {year}
  {1988})}\BibitemShut {NoStop}%
\bibitem [{\citenamefont {Chupp}\ \emph {et~al.}(1994)\citenamefont {Chupp},
  \citenamefont {Hoare}, \citenamefont {Walsworth},\ and\ \citenamefont
  {Wu}}]{PRL1994Chupp}%
  \BibitemOpen
  \bibfield  {author} {\bibinfo {author} {\bibfnamefont {T.~E.}\ \bibnamefont
  {Chupp}}, \bibinfo {author} {\bibfnamefont {R.~J.}\ \bibnamefont {Hoare}},
  \bibinfo {author} {\bibfnamefont {R.~L.}\ \bibnamefont {Walsworth}},\ and\
  \bibinfo {author} {\bibfnamefont {B.}~\bibnamefont {Wu}},\ }\bibfield
  {title} {\bibinfo {title} {Spin-exchange-pumped $^{3}\mathrm{He}$ and
  $^{129}\mathrm{Xe}$ zeeman masers},\ }\href
  {https://doi.org/10.1103/PhysRevLett.72.2363} {\bibfield  {journal} {\bibinfo
   {journal} {Phys. Rev. Lett.}\ }\textbf {\bibinfo {volume} {72}},\ \bibinfo
  {pages} {2363} (\bibinfo {year} {1994})}\BibitemShut {NoStop}%
\bibitem [{\citenamefont {Stoner}\ \emph {et~al.}(1996)\citenamefont {Stoner},
  \citenamefont {Rosenberry}, \citenamefont {Wright}, \citenamefont {Chupp},
  \citenamefont {Oteiza},\ and\ \citenamefont {Walsworth}}]{PRL1996Stoner}%
  \BibitemOpen
  \bibfield  {author} {\bibinfo {author} {\bibfnamefont {R.~E.}\ \bibnamefont
  {Stoner}}, \bibinfo {author} {\bibfnamefont {M.~A.}\ \bibnamefont
  {Rosenberry}}, \bibinfo {author} {\bibfnamefont {J.~T.}\ \bibnamefont
  {Wright}}, \bibinfo {author} {\bibfnamefont {T.~E.}\ \bibnamefont {Chupp}},
  \bibinfo {author} {\bibfnamefont {E.~R.}\ \bibnamefont {Oteiza}},\ and\
  \bibinfo {author} {\bibfnamefont {R.~L.}\ \bibnamefont {Walsworth}},\
  }\bibfield  {title} {\bibinfo {title} {Demonstration of a two species noble
  gas maser},\ }\href {https://doi.org/10.1103/PhysRevLett.77.3971} {\bibfield
  {journal} {\bibinfo  {journal} {Phys. Rev. Lett.}\ }\textbf {\bibinfo
  {volume} {77}},\ \bibinfo {pages} {3971} (\bibinfo {year}
  {1996})}\BibitemShut {NoStop}%
\bibitem [{\citenamefont {Bear}\ \emph {et~al.}(1998)\citenamefont {Bear},
  \citenamefont {Chupp}, \citenamefont {Cooper}, \citenamefont {DeDeo},
  \citenamefont {Rosenberry}, \citenamefont {Stoner},\ and\ \citenamefont
  {Walsworth}}]{PRA1998Bear}%
  \BibitemOpen
  \bibfield  {author} {\bibinfo {author} {\bibfnamefont {D.}~\bibnamefont
  {Bear}}, \bibinfo {author} {\bibfnamefont {T.~E.}\ \bibnamefont {Chupp}},
  \bibinfo {author} {\bibfnamefont {K.}~\bibnamefont {Cooper}}, \bibinfo
  {author} {\bibfnamefont {S.}~\bibnamefont {DeDeo}}, \bibinfo {author}
  {\bibfnamefont {M.}~\bibnamefont {Rosenberry}}, \bibinfo {author}
  {\bibfnamefont {R.~E.}\ \bibnamefont {Stoner}},\ and\ \bibinfo {author}
  {\bibfnamefont {R.~L.}\ \bibnamefont {Walsworth}},\ }\bibfield  {title}
  {\bibinfo {title} {Improved frequency stability of the dual-noble-gas
  maser},\ }\href {https://doi.org/10.1103/PhysRevA.57.5006} {\bibfield
  {journal} {\bibinfo  {journal} {Phys. Rev. A}\ }\textbf {\bibinfo {volume}
  {57}},\ \bibinfo {pages} {5006} (\bibinfo {year} {1998})}\BibitemShut
  {NoStop}%
\bibitem [{\citenamefont {Bear}\ \emph {et~al.}(2000)\citenamefont {Bear},
  \citenamefont {Stoner}, \citenamefont {Walsworth}, \citenamefont
  {Kosteleck\'y},\ and\ \citenamefont {Lane}}]{PRL2000Bear}%
  \BibitemOpen
  \bibfield  {author} {\bibinfo {author} {\bibfnamefont {D.}~\bibnamefont
  {Bear}}, \bibinfo {author} {\bibfnamefont {R.~E.}\ \bibnamefont {Stoner}},
  \bibinfo {author} {\bibfnamefont {R.~L.}\ \bibnamefont {Walsworth}}, \bibinfo
  {author} {\bibfnamefont {V.~A.}\ \bibnamefont {Kosteleck\'y}},\ and\ \bibinfo
  {author} {\bibfnamefont {C.~D.}\ \bibnamefont {Lane}},\ }\bibfield  {title}
  {\bibinfo {title} {Limit on lorentz and cpt violation of the neutron using a
  two-species noble-gas maser},\ }\href
  {https://doi.org/10.1103/PhysRevLett.85.5038} {\bibfield  {journal} {\bibinfo
   {journal} {Phys. Rev. Lett.}\ }\textbf {\bibinfo {volume} {85}},\ \bibinfo
  {pages} {5038} (\bibinfo {year} {2000})}\BibitemShut {NoStop}%
\bibitem [{\citenamefont {Bevington}\ \emph {et~al.}(2020)\citenamefont
  {Bevington}, \citenamefont {Gartman}, \citenamefont {Stadnik},\ and\
  \citenamefont {Chalupczak}}]{PRA2020Bevington}%
  \BibitemOpen
  \bibfield  {author} {\bibinfo {author} {\bibfnamefont {P.}~\bibnamefont
  {Bevington}}, \bibinfo {author} {\bibfnamefont {R.}~\bibnamefont {Gartman}},
  \bibinfo {author} {\bibfnamefont {Y.~V.}\ \bibnamefont {Stadnik}},\ and\
  \bibinfo {author} {\bibfnamefont {W.}~\bibnamefont {Chalupczak}},\ }\bibfield
   {title} {\bibinfo {title} {Dual-frequency cesium spin maser},\ }\href
  {https://doi.org/10.1103/PhysRevA.102.032804} {\bibfield  {journal} {\bibinfo
   {journal} {Phys. Rev. A}\ }\textbf {\bibinfo {volume} {102}},\ \bibinfo
  {pages} {032804} (\bibinfo {year} {2020})}\BibitemShut {NoStop}%
\bibitem [{\citenamefont {Wang}\ \emph {et~al.}(2023)\citenamefont {Wang},
  \citenamefont {Peng}, \citenamefont {Xiong}, \citenamefont {Zheng},
  \citenamefont {Luo},\ and\ \citenamefont {Guo}}]{PRAppl2023GuoHong}%
  \BibitemOpen
  \bibfield  {author} {\bibinfo {author} {\bibfnamefont {Z.}~\bibnamefont
  {Wang}}, \bibinfo {author} {\bibfnamefont {X.}~\bibnamefont {Peng}}, \bibinfo
  {author} {\bibfnamefont {Z.}~\bibnamefont {Xiong}}, \bibinfo {author}
  {\bibfnamefont {J.}~\bibnamefont {Zheng}}, \bibinfo {author} {\bibfnamefont
  {H.}~\bibnamefont {Luo}},\ and\ \bibinfo {author} {\bibfnamefont
  {H.}~\bibnamefont {Guo}},\ }\bibfield  {title} {\bibinfo {title} {Atomic
  comagnetometer with a closed-loop optically aligned ${}^{87}$$\mathrm{Rb}$
  dual-frequency oscillator},\ }\href
  {https://doi.org/10.1103/PhysRevApplied.19.024021} {\bibfield  {journal}
  {\bibinfo  {journal} {Phys. Rev. Appl.}\ }\textbf {\bibinfo {volume} {19}},\
  \bibinfo {pages} {024021} (\bibinfo {year} {2023})}\BibitemShut {NoStop}%
\bibitem [{\citenamefont {Yoshimi}\ \emph {et~al.}(2002)\citenamefont
  {Yoshimi}, \citenamefont {Asahi}, \citenamefont {Sakai}, \citenamefont
  {Tsuda}, \citenamefont {Yogo}, \citenamefont {Ogawa}, \citenamefont
  {Suzuki},\ and\ \citenamefont {Nagakura}}]{PLA2002Yoshimi}%
  \BibitemOpen
  \bibfield  {author} {\bibinfo {author} {\bibfnamefont {A.}~\bibnamefont
  {Yoshimi}}, \bibinfo {author} {\bibfnamefont {K.}~\bibnamefont {Asahi}},
  \bibinfo {author} {\bibfnamefont {K.}~\bibnamefont {Sakai}}, \bibinfo
  {author} {\bibfnamefont {M.}~\bibnamefont {Tsuda}}, \bibinfo {author}
  {\bibfnamefont {K.}~\bibnamefont {Yogo}}, \bibinfo {author} {\bibfnamefont
  {H.}~\bibnamefont {Ogawa}}, \bibinfo {author} {\bibfnamefont
  {T.}~\bibnamefont {Suzuki}},\ and\ \bibinfo {author} {\bibfnamefont
  {M.}~\bibnamefont {Nagakura}},\ }\bibfield  {title} {\bibinfo {title}
  {Nuclear spin maser with an artificial feedback mechanism},\ }\href
  {https://doi.org/10.1016/S0375-9601(02)01324-5} {\bibfield  {journal}
  {\bibinfo  {journal} {PHYSICS LETTERS A}\ }\textbf {\bibinfo {volume}
  {304}},\ \bibinfo {pages} {13} (\bibinfo {year} {2002})}\BibitemShut
  {NoStop}%
\bibitem [{\citenamefont {Sato}\ \emph {et~al.}(2018)\citenamefont {Sato},
  \citenamefont {Ichikawa}, \citenamefont {Kojima}, \citenamefont {Funayama},
  \citenamefont {Tanaka}, \citenamefont {Inoue}, \citenamefont {Uchiyama},
  \citenamefont {Gladkov}, \citenamefont {Takamine}, \citenamefont {Sakamoto},
  \citenamefont {Ohtomo}, \citenamefont {Hirao}, \citenamefont {Chikamori},
  \citenamefont {Hikota}, \citenamefont {Suzuki}, \citenamefont {Tsuchiya},
  \citenamefont {Furukawa}, \citenamefont {Yoshimi}, \citenamefont {Bidinosti},
  \citenamefont {Ino}, \citenamefont {Ueno}, \citenamefont {Matsuo},
  \citenamefont {Fukuyama}, \citenamefont {Yoshinaga}, \citenamefont {Sakemi},\
  and\ \citenamefont {Asahi}}]{PLA2018Sato}%
  \BibitemOpen
  \bibfield  {author} {\bibinfo {author} {\bibfnamefont {T.}~\bibnamefont
  {Sato}}, \bibinfo {author} {\bibfnamefont {Y.}~\bibnamefont {Ichikawa}},
  \bibinfo {author} {\bibfnamefont {S.}~\bibnamefont {Kojima}}, \bibinfo
  {author} {\bibfnamefont {C.}~\bibnamefont {Funayama}}, \bibinfo {author}
  {\bibfnamefont {S.}~\bibnamefont {Tanaka}}, \bibinfo {author} {\bibfnamefont
  {T.}~\bibnamefont {Inoue}}, \bibinfo {author} {\bibfnamefont
  {A.}~\bibnamefont {Uchiyama}}, \bibinfo {author} {\bibfnamefont
  {A.}~\bibnamefont {Gladkov}}, \bibinfo {author} {\bibfnamefont
  {A.}~\bibnamefont {Takamine}}, \bibinfo {author} {\bibfnamefont
  {Y.}~\bibnamefont {Sakamoto}}, \bibinfo {author} {\bibfnamefont
  {Y.}~\bibnamefont {Ohtomo}}, \bibinfo {author} {\bibfnamefont
  {C.}~\bibnamefont {Hirao}}, \bibinfo {author} {\bibfnamefont
  {M.}~\bibnamefont {Chikamori}}, \bibinfo {author} {\bibfnamefont
  {E.}~\bibnamefont {Hikota}}, \bibinfo {author} {\bibfnamefont
  {T.}~\bibnamefont {Suzuki}}, \bibinfo {author} {\bibfnamefont
  {M.}~\bibnamefont {Tsuchiya}}, \bibinfo {author} {\bibfnamefont
  {T.}~\bibnamefont {Furukawa}}, \bibinfo {author} {\bibfnamefont
  {A.}~\bibnamefont {Yoshimi}}, \bibinfo {author} {\bibfnamefont
  {C.}~\bibnamefont {Bidinosti}}, \bibinfo {author} {\bibfnamefont
  {T.}~\bibnamefont {Ino}}, \bibinfo {author} {\bibfnamefont {H.}~\bibnamefont
  {Ueno}}, \bibinfo {author} {\bibfnamefont {Y.}~\bibnamefont {Matsuo}},
  \bibinfo {author} {\bibfnamefont {T.}~\bibnamefont {Fukuyama}}, \bibinfo
  {author} {\bibfnamefont {N.}~\bibnamefont {Yoshinaga}}, \bibinfo {author}
  {\bibfnamefont {Y.}~\bibnamefont {Sakemi}},\ and\ \bibinfo {author}
  {\bibfnamefont {K.}~\bibnamefont {Asahi}},\ }\bibfield  {title} {\bibinfo
  {title} {Development of co-located 129xe and 131xe nuclear spin masers with
  external feedback scheme},\ }\href
  {https://doi.org/https://doi.org/10.1016/j.physleta.2017.12.003} {\bibfield
  {journal} {\bibinfo  {journal} {Physics Letters A}\ }\textbf {\bibinfo
  {volume} {382}},\ \bibinfo {pages} {588} (\bibinfo {year}
  {2018})}\BibitemShut {NoStop}%
\bibitem [{\citenamefont {Rosenberry}\ and\ \citenamefont
  {Chupp}(2001)}]{PRL2001Rosenberry}%
  \BibitemOpen
  \bibfield  {author} {\bibinfo {author} {\bibfnamefont {M.~A.}\ \bibnamefont
  {Rosenberry}}\ and\ \bibinfo {author} {\bibfnamefont {T.~E.}\ \bibnamefont
  {Chupp}},\ }\bibfield  {title} {\bibinfo {title} {Atomic electric dipole
  moment measurement using spin exchange pumped masers of ${}^{129}\mathrm{Xe}$
  and ${}^{3}\mathrm{He}$},\ }\href {https://doi.org/10.1103/PhysRevLett.86.22}
  {\bibfield  {journal} {\bibinfo  {journal} {Phys. Rev. Lett.}\ }\textbf
  {\bibinfo {volume} {86}},\ \bibinfo {pages} {22} (\bibinfo {year}
  {2001})}\BibitemShut {NoStop}%
\bibitem [{\citenamefont {Afach}\ \emph {et~al.}(2021)\citenamefont {Afach},
  \citenamefont {Buchler}, \citenamefont {Budker}, \citenamefont {Dailey},
  \citenamefont {Derevianko}, \citenamefont {Dumont}, \citenamefont {Figueroa},
  \citenamefont {Gerhardt}, \citenamefont {Grujic}, \citenamefont {Guo},
  \citenamefont {Hao}, \citenamefont {Hamilton}, \citenamefont {Hedges},
  \citenamefont {Jackson~Kimball}, \citenamefont {Kim}, \citenamefont {Khamis},
  \citenamefont {Kornack}, \citenamefont {Lebedev}, \citenamefont {Lu},
  \citenamefont {Masia-Roig}, \citenamefont {Monroy}, \citenamefont {Padniuk},
  \citenamefont {Palm}, \citenamefont {Park}, \citenamefont {Paul},
  \citenamefont {Penaflor}, \citenamefont {Peng}, \citenamefont {Pospelov},
  \citenamefont {Preston}, \citenamefont {Pustelny}, \citenamefont {Scholtes},
  \citenamefont {Segura}, \citenamefont {Semertzidis}, \citenamefont {Sheng},
  \citenamefont {Shin}, \citenamefont {Smiga}, \citenamefont {Stalnaker},
  \citenamefont {Sulai}, \citenamefont {Tandon}, \citenamefont {Wang},
  \citenamefont {Weis}, \citenamefont {Wickenbrock}, \citenamefont {Wilson},
  \citenamefont {Wu}, \citenamefont {Wurm}, \citenamefont {Xiao}, \citenamefont
  {Yang}, \citenamefont {Yu},\ and\ \citenamefont
  {Zhang}}]{NP2021DefectDarkMatter}%
  \BibitemOpen
  \bibfield  {author} {\bibinfo {author} {\bibfnamefont {S.}~\bibnamefont
  {Afach}}, \bibinfo {author} {\bibfnamefont {B.~C.}\ \bibnamefont {Buchler}},
  \bibinfo {author} {\bibfnamefont {D.}~\bibnamefont {Budker}}, \bibinfo
  {author} {\bibfnamefont {C.}~\bibnamefont {Dailey}}, \bibinfo {author}
  {\bibfnamefont {A.}~\bibnamefont {Derevianko}}, \bibinfo {author}
  {\bibfnamefont {V.}~\bibnamefont {Dumont}}, \bibinfo {author} {\bibfnamefont
  {N.~L.}\ \bibnamefont {Figueroa}}, \bibinfo {author} {\bibfnamefont
  {I.}~\bibnamefont {Gerhardt}}, \bibinfo {author} {\bibfnamefont {Z.~D.}\
  \bibnamefont {Grujic}}, \bibinfo {author} {\bibfnamefont {H.}~\bibnamefont
  {Guo}}, \bibinfo {author} {\bibfnamefont {C.}~\bibnamefont {Hao}}, \bibinfo
  {author} {\bibfnamefont {P.~S.}\ \bibnamefont {Hamilton}}, \bibinfo {author}
  {\bibfnamefont {M.}~\bibnamefont {Hedges}}, \bibinfo {author} {\bibfnamefont
  {D.~F.}\ \bibnamefont {Jackson~Kimball}}, \bibinfo {author} {\bibfnamefont
  {D.}~\bibnamefont {Kim}}, \bibinfo {author} {\bibfnamefont {S.}~\bibnamefont
  {Khamis}}, \bibinfo {author} {\bibfnamefont {T.}~\bibnamefont {Kornack}},
  \bibinfo {author} {\bibfnamefont {V.}~\bibnamefont {Lebedev}}, \bibinfo
  {author} {\bibfnamefont {Z.-T.}\ \bibnamefont {Lu}}, \bibinfo {author}
  {\bibfnamefont {H.}~\bibnamefont {Masia-Roig}}, \bibinfo {author}
  {\bibfnamefont {M.}~\bibnamefont {Monroy}}, \bibinfo {author} {\bibfnamefont
  {M.}~\bibnamefont {Padniuk}}, \bibinfo {author} {\bibfnamefont {C.~A.}\
  \bibnamefont {Palm}}, \bibinfo {author} {\bibfnamefont {S.~Y.}\ \bibnamefont
  {Park}}, \bibinfo {author} {\bibfnamefont {K.~V.}\ \bibnamefont {Paul}},
  \bibinfo {author} {\bibfnamefont {A.}~\bibnamefont {Penaflor}}, \bibinfo
  {author} {\bibfnamefont {X.}~\bibnamefont {Peng}}, \bibinfo {author}
  {\bibfnamefont {M.}~\bibnamefont {Pospelov}}, \bibinfo {author}
  {\bibfnamefont {R.}~\bibnamefont {Preston}}, \bibinfo {author} {\bibfnamefont
  {S.}~\bibnamefont {Pustelny}}, \bibinfo {author} {\bibfnamefont
  {T.}~\bibnamefont {Scholtes}}, \bibinfo {author} {\bibfnamefont {P.~C.}\
  \bibnamefont {Segura}}, \bibinfo {author} {\bibfnamefont {Y.~K.}\
  \bibnamefont {Semertzidis}}, \bibinfo {author} {\bibfnamefont
  {D.}~\bibnamefont {Sheng}}, \bibinfo {author} {\bibfnamefont {Y.~C.}\
  \bibnamefont {Shin}}, \bibinfo {author} {\bibfnamefont {J.~A.}\ \bibnamefont
  {Smiga}}, \bibinfo {author} {\bibfnamefont {J.~E.}\ \bibnamefont
  {Stalnaker}}, \bibinfo {author} {\bibfnamefont {I.}~\bibnamefont {Sulai}},
  \bibinfo {author} {\bibfnamefont {D.}~\bibnamefont {Tandon}}, \bibinfo
  {author} {\bibfnamefont {T.}~\bibnamefont {Wang}}, \bibinfo {author}
  {\bibfnamefont {A.}~\bibnamefont {Weis}}, \bibinfo {author} {\bibfnamefont
  {A.}~\bibnamefont {Wickenbrock}}, \bibinfo {author} {\bibfnamefont
  {T.}~\bibnamefont {Wilson}}, \bibinfo {author} {\bibfnamefont
  {T.}~\bibnamefont {Wu}}, \bibinfo {author} {\bibfnamefont {D.}~\bibnamefont
  {Wurm}}, \bibinfo {author} {\bibfnamefont {W.}~\bibnamefont {Xiao}}, \bibinfo
  {author} {\bibfnamefont {Y.}~\bibnamefont {Yang}}, \bibinfo {author}
  {\bibfnamefont {D.}~\bibnamefont {Yu}},\ and\ \bibinfo {author}
  {\bibfnamefont {J.}~\bibnamefont {Zhang}},\ }\bibfield  {title} {\bibinfo
  {title} {Search for topological defect dark matter with a global network of
  optical magnetometers},\ }\href {https://doi.org/10.1038/s41567-021-01393-y}
  {\bibfield  {journal} {\bibinfo  {journal} {NATURE PHYSICS}\ }\textbf
  {\bibinfo {volume} {17}},\ \bibinfo {pages} {1396+} (\bibinfo {year}
  {2021})}\BibitemShut {NoStop}%
\bibitem [{\citenamefont {Jiang}\ \emph
  {et~al.}(2021{\natexlab{a}})\citenamefont {Jiang}, \citenamefont {Su},
  \citenamefont {Wu}, \citenamefont {Peng},\ and\ \citenamefont
  {Budker}}]{SA2021FloquetMaser}%
  \BibitemOpen
  \bibfield  {author} {\bibinfo {author} {\bibfnamefont {M.}~\bibnamefont
  {Jiang}}, \bibinfo {author} {\bibfnamefont {H.}~\bibnamefont {Su}}, \bibinfo
  {author} {\bibfnamefont {Z.}~\bibnamefont {Wu}}, \bibinfo {author}
  {\bibfnamefont {X.}~\bibnamefont {Peng}},\ and\ \bibinfo {author}
  {\bibfnamefont {D.}~\bibnamefont {Budker}},\ }\bibfield  {title} {\bibinfo
  {title} {Floquet maser},\ }\bibfield  {journal} {\bibinfo  {journal} {SCIENCE
  ADVANCES}\ }\textbf {\bibinfo {volume} {7}},\ \href
  {https://doi.org/10.1126/sciadv.abe0719} {10.1126/sciadv.abe0719} (\bibinfo
  {year} {2021}{\natexlab{a}})\BibitemShut {NoStop}%
\bibitem [{\citenamefont {Jiang}\ \emph
  {et~al.}(2021{\natexlab{b}})\citenamefont {Jiang}, \citenamefont {Su},
  \citenamefont {Garcon}, \citenamefont {Peng},\ and\ \citenamefont
  {Budker}}]{NP2021PengXinhua}%
  \BibitemOpen
  \bibfield  {author} {\bibinfo {author} {\bibfnamefont {M.}~\bibnamefont
  {Jiang}}, \bibinfo {author} {\bibfnamefont {H.}~\bibnamefont {Su}}, \bibinfo
  {author} {\bibfnamefont {A.}~\bibnamefont {Garcon}}, \bibinfo {author}
  {\bibfnamefont {X.}~\bibnamefont {Peng}},\ and\ \bibinfo {author}
  {\bibfnamefont {D.}~\bibnamefont {Budker}},\ }\bibfield  {title} {\bibinfo
  {title} {Search for axion-like dark matter with spin-based amplifiers},\
  }\href {https://doi.org/10.1038/s41567-021-01392-z} {\bibfield  {journal}
  {\bibinfo  {journal} {NATURE PHYSICS}\ }\textbf {\bibinfo {volume} {17}},\
  \bibinfo {pages} {1402+} (\bibinfo {year} {2021}{\natexlab{b}})}\BibitemShut
  {NoStop}%
\bibitem [{\citenamefont {Bloch}\ \emph {et~al.}(2022)\citenamefont {Bloch},
  \citenamefont {Ronen}, \citenamefont {Shaham}, \citenamefont {Katz},
  \citenamefont {Volansky},\ and\ \citenamefont {Katz}}]{SA2022Bloch}%
  \BibitemOpen
  \bibfield  {author} {\bibinfo {author} {\bibfnamefont {I.~M.}\ \bibnamefont
  {Bloch}}, \bibinfo {author} {\bibfnamefont {G.}~\bibnamefont {Ronen}},
  \bibinfo {author} {\bibfnamefont {R.}~\bibnamefont {Shaham}}, \bibinfo
  {author} {\bibfnamefont {O.}~\bibnamefont {Katz}}, \bibinfo {author}
  {\bibfnamefont {T.}~\bibnamefont {Volansky}},\ and\ \bibinfo {author}
  {\bibfnamefont {O.}~\bibnamefont {Katz}},\ }\bibfield  {title} {\bibinfo
  {title} {New constraints on axion-like dark matter using a floquet quantum
  detector},\ }\bibfield  {journal} {\bibinfo  {journal} {SCIENCE ADVANCES}\
  }\textbf {\bibinfo {volume} {8}},\ \href
  {https://doi.org/10.1126/sciadv.abl8919} {10.1126/sciadv.abl8919} (\bibinfo
  {year} {2022})\BibitemShut {NoStop}%
\bibitem [{\citenamefont {Li}\ \emph {et~al.}(2023)\citenamefont {Li},
  \citenamefont {Ma}, \citenamefont {Liu}, \citenamefont {Yun},\ and\
  \citenamefont {Zhang}}]{PRAppl2023Self}%
  \BibitemOpen
  \bibfield  {author} {\bibinfo {author} {\bibfnamefont {E.}~\bibnamefont
  {Li}}, \bibinfo {author} {\bibfnamefont {Q.}~\bibnamefont {Ma}}, \bibinfo
  {author} {\bibfnamefont {G.}~\bibnamefont {Liu}}, \bibinfo {author}
  {\bibfnamefont {P.}~\bibnamefont {Yun}},\ and\ \bibinfo {author}
  {\bibfnamefont {S.}~\bibnamefont {Zhang}},\ }\bibfield  {title} {\bibinfo
  {title} {Self-driven hybrid atomic spin oscillator},\ }\href
  {https://doi.org/10.1103/PhysRevApplied.20.014029} {\bibfield  {journal}
  {\bibinfo  {journal} {Phys. Rev. Appl.}\ }\textbf {\bibinfo {volume} {20}},\
  \bibinfo {pages} {014029} (\bibinfo {year} {2023})}\BibitemShut {NoStop}%
\bibitem [{\citenamefont {Bevington}\ \emph {et~al.}(2019)\citenamefont
  {Bevington}, \citenamefont {Gartman},\ and\ \citenamefont
  {Chalupczak}}]{APL2019Bevington}%
  \BibitemOpen
  \bibfield  {author} {\bibinfo {author} {\bibfnamefont {P.}~\bibnamefont
  {Bevington}}, \bibinfo {author} {\bibfnamefont {R.}~\bibnamefont {Gartman}},\
  and\ \bibinfo {author} {\bibfnamefont {W.}~\bibnamefont {Chalupczak}},\
  }\bibfield  {title} {\bibinfo {title} {Alkali-metal spin maser for
  non-destructive tests},\ }\bibfield  {journal} {\bibinfo  {journal} {APPLIED
  PHYSICS LETTERS}\ }\textbf {\bibinfo {volume} {115}},\ \href
  {https://doi.org/10.1063/1.5121606} {10.1063/1.5121606} (\bibinfo {year}
  {2019})\BibitemShut {NoStop}%
\bibitem [{\citenamefont {Wang}\ \emph {et~al.}(2017)\citenamefont {Wang},
  \citenamefont {Peng}, \citenamefont {Luo},\ and\ \citenamefont
  {Guo}}]{JMR2017GuoHong}%
  \BibitemOpen
  \bibfield  {author} {\bibinfo {author} {\bibfnamefont {Z.}~\bibnamefont
  {Wang}}, \bibinfo {author} {\bibfnamefont {X.}~\bibnamefont {Peng}}, \bibinfo
  {author} {\bibfnamefont {H.}~\bibnamefont {Luo}},\ and\ \bibinfo {author}
  {\bibfnamefont {H.}~\bibnamefont {Guo}},\ }\bibfield  {title} {\bibinfo
  {title} {Comparison of operation modes for spin-exchange optically-pumped
  spin oscillators},\ }\href {https://doi.org/10.1016/j.jmr.2017.03.007}
  {\bibfield  {journal} {\bibinfo  {journal} {JOURNAL OF MAGNETIC RESONANCE}\
  }\textbf {\bibinfo {volume} {278}},\ \bibinfo {pages} {134} (\bibinfo {year}
  {2017})}\BibitemShut {NoStop}%
\bibitem [{\citenamefont {Feng}\ \emph {et~al.}(2025)\citenamefont {Feng},
  \citenamefont {Wu},\ and\ \citenamefont {Liu}}]{PRA2025Nonlinear}%
  \BibitemOpen
  \bibfield  {author} {\bibinfo {author} {\bibfnamefont {M.}~\bibnamefont
  {Feng}}, \bibinfo {author} {\bibfnamefont {L.}~\bibnamefont {Wu}},\ and\
  \bibinfo {author} {\bibfnamefont {G.}~\bibnamefont {Liu}},\ }\bibfield
  {title} {\bibinfo {title} {Nonlinear dynamics in an artificial feedback spin
  maser},\ }\bibfield  {journal} {\bibinfo  {journal} {PHYSICAL REVIEW A}\
  }\textbf {\bibinfo {volume} {111}},\ \href
  {https://doi.org/10.1103/PhysRevA.111.023118} {10.1103/PhysRevA.111.023118}
  (\bibinfo {year} {2025})\BibitemShut {NoStop}%
\bibitem [{\citenamefont {Wang}\ \emph {et~al.}(2025)\citenamefont {Wang},
  \citenamefont {Feng}, \citenamefont {Ma}, \citenamefont {Cai}, \citenamefont
  {Li},\ and\ \citenamefont {Liu}}]{CP2025TC}%
  \BibitemOpen
  \bibfield  {author} {\bibinfo {author} {\bibfnamefont {W.}~\bibnamefont
  {Wang}}, \bibinfo {author} {\bibfnamefont {M.}~\bibnamefont {Feng}}, \bibinfo
  {author} {\bibfnamefont {Q.}~\bibnamefont {Ma}}, \bibinfo {author}
  {\bibfnamefont {Z.}~\bibnamefont {Cai}}, \bibinfo {author} {\bibfnamefont
  {E.}~\bibnamefont {Li}},\ and\ \bibinfo {author} {\bibfnamefont
  {G.}~\bibnamefont {Liu}},\ }\bibfield  {title} {\bibinfo {title} {Observation
  of time crystal in a spin maser system},\ }\bibfield  {journal} {\bibinfo
  {journal} {COMMUNICATIONS PHYSICS}\ }\textbf {\bibinfo {volume} {8}},\ \href
  {https://doi.org/10.1038/s42005-025-02117-x} {10.1038/s42005-025-02117-x}
  (\bibinfo {year} {2025})\BibitemShut {NoStop}%
\bibitem [{\citenamefont {London}\ \emph {et~al.}(2014)\citenamefont {London},
  \citenamefont {Balasubramanian}, \citenamefont {Naydenov}, \citenamefont
  {McGuinness},\ and\ \citenamefont {Jelezko}}]{PRA2014RWA}%
  \BibitemOpen
  \bibfield  {author} {\bibinfo {author} {\bibfnamefont {P.}~\bibnamefont
  {London}}, \bibinfo {author} {\bibfnamefont {P.}~\bibnamefont
  {Balasubramanian}}, \bibinfo {author} {\bibfnamefont {B.}~\bibnamefont
  {Naydenov}}, \bibinfo {author} {\bibfnamefont {L.~P.}\ \bibnamefont
  {McGuinness}},\ and\ \bibinfo {author} {\bibfnamefont {F.}~\bibnamefont
  {Jelezko}},\ }\bibfield  {title} {\bibinfo {title} {Strong driving of a
  single spin using arbitrarily polarized fields},\ }\bibfield  {journal}
  {\bibinfo  {journal} {PHYSICAL REVIEW A}\ }\textbf {\bibinfo {volume} {90}},\
  \href {https://doi.org/10.1103/PhysRevA.90.012302}
  {10.1103/PhysRevA.90.012302} (\bibinfo {year} {2014})\BibitemShut {NoStop}%
\bibitem [{\citenamefont {Laucht}\ \emph {et~al.}(2016)\citenamefont {Laucht},
  \citenamefont {Simmons}, \citenamefont {Kalra}, \citenamefont {Tosi},
  \citenamefont {Dehollain}, \citenamefont {Muhonen}, \citenamefont {Freer},
  \citenamefont {Hudson}, \citenamefont {Itoh}, \citenamefont {Jamieson},
  \citenamefont {McCallum}, \citenamefont {Dzurak},\ and\ \citenamefont
  {Morello}}]{PRB2016RWA}%
  \BibitemOpen
  \bibfield  {author} {\bibinfo {author} {\bibfnamefont {A.}~\bibnamefont
  {Laucht}}, \bibinfo {author} {\bibfnamefont {S.}~\bibnamefont {Simmons}},
  \bibinfo {author} {\bibfnamefont {R.}~\bibnamefont {Kalra}}, \bibinfo
  {author} {\bibfnamefont {G.}~\bibnamefont {Tosi}}, \bibinfo {author}
  {\bibfnamefont {J.~P.}\ \bibnamefont {Dehollain}}, \bibinfo {author}
  {\bibfnamefont {J.~T.}\ \bibnamefont {Muhonen}}, \bibinfo {author}
  {\bibfnamefont {S.}~\bibnamefont {Freer}}, \bibinfo {author} {\bibfnamefont
  {F.~E.}\ \bibnamefont {Hudson}}, \bibinfo {author} {\bibfnamefont {K.~M.}\
  \bibnamefont {Itoh}}, \bibinfo {author} {\bibfnamefont {D.~N.}\ \bibnamefont
  {Jamieson}}, \bibinfo {author} {\bibfnamefont {J.~C.}\ \bibnamefont
  {McCallum}}, \bibinfo {author} {\bibfnamefont {A.~S.}\ \bibnamefont
  {Dzurak}},\ and\ \bibinfo {author} {\bibfnamefont {A.}~\bibnamefont
  {Morello}},\ }\bibfield  {title} {\bibinfo {title} {Breaking the rotating
  wave approximation for a strongly driven dressed single-electron spin},\
  }\bibfield  {journal} {\bibinfo  {journal} {PHYSICAL REVIEW B}\ }\textbf
  {\bibinfo {volume} {94}},\ \href {https://doi.org/10.1103/PhysRevB.94.161302}
  {10.1103/PhysRevB.94.161302} (\bibinfo {year} {2016})\BibitemShut {NoStop}%
\bibitem [{\citenamefont {Rao}\ and\ \citenamefont {Suter}(2017)}]{PRA2017RWA}%
  \BibitemOpen
  \bibfield  {author} {\bibinfo {author} {\bibfnamefont {K.~R.~K.}\
  \bibnamefont {Rao}}\ and\ \bibinfo {author} {\bibfnamefont {D.}~\bibnamefont
  {Suter}},\ }\bibfield  {title} {\bibinfo {title} {Nonlinear dynamics of a
  two-level system of a single spin driven beyond the rotating-wave
  approximation},\ }\bibfield  {journal} {\bibinfo  {journal} {PHYSICAL REVIEW
  A}\ }\textbf {\bibinfo {volume} {95}},\ \href
  {https://doi.org/10.1103/PhysRevA.95.053804} {10.1103/PhysRevA.95.053804}
  (\bibinfo {year} {2017})\BibitemShut {NoStop}%
\bibitem [{\citenamefont {Zhang}\ \emph {et~al.}(2024)\citenamefont {Zhang},
  \citenamefont {Wang}, \citenamefont {Qiao}, \citenamefont {Zhang},
  \citenamefont {Liang}, \citenamefont {Wu}, \citenamefont {Wang},
  \citenamefont {Liu},\ and\ \citenamefont {Zhang}}]{SB2024RWA}%
  \BibitemOpen
  \bibfield  {author} {\bibinfo {author} {\bibfnamefont {H.}~\bibnamefont
  {Zhang}}, \bibinfo {author} {\bibfnamefont {W.~W.}\ \bibnamefont {Wang}},
  \bibinfo {author} {\bibfnamefont {C.}~\bibnamefont {Qiao}}, \bibinfo {author}
  {\bibfnamefont {L.}~\bibnamefont {Zhang}}, \bibinfo {author} {\bibfnamefont
  {M.-C.}\ \bibnamefont {Liang}}, \bibinfo {author} {\bibfnamefont
  {R.}~\bibnamefont {Wu}}, \bibinfo {author} {\bibfnamefont {X.-J.}\
  \bibnamefont {Wang}}, \bibinfo {author} {\bibfnamefont {X.-J.}\ \bibnamefont
  {Liu}},\ and\ \bibinfo {author} {\bibfnamefont {X.}~\bibnamefont {Zhang}},\
  }\bibfield  {title} {\bibinfo {title} {Topological spin-orbit-coupled
  fermions beyond rotating wave approximation},\ }\href
  {https://doi.org/10.1016/j.scib.2024.01.018} {\bibfield  {journal} {\bibinfo
  {journal} {SCIENCE BULLETIN}\ }\textbf {\bibinfo {volume} {69}},\ \bibinfo
  {pages} {747} (\bibinfo {year} {2024})}\BibitemShut {NoStop}%
\bibitem [{\citenamefont {Wang}\ \emph {et~al.}(2026)\citenamefont {Wang},
  \citenamefont {Li}, \citenamefont {Li}, \citenamefont {Wu}, \citenamefont
  {Ma}, \citenamefont {Zhang},\ and\ \citenamefont {Liu}}]{2026PulseModComb}%
  \BibitemOpen
  \bibfield  {author} {\bibinfo {author} {\bibfnamefont {W.}~\bibnamefont
  {Wang}}, \bibinfo {author} {\bibfnamefont {Q.}~\bibnamefont {Li}}, \bibinfo
  {author} {\bibfnamefont {E.}~\bibnamefont {Li}}, \bibinfo {author}
  {\bibfnamefont {L.}~\bibnamefont {Wu}}, \bibinfo {author} {\bibfnamefont
  {Q.}~\bibnamefont {Ma}}, \bibinfo {author} {\bibfnamefont {S.}~\bibnamefont
  {Zhang}},\ and\ \bibinfo {author} {\bibfnamefont {G.}~\bibnamefont {Liu}},\
  }\bibfield  {title} {\bibinfo {title} {Ultralow frequency magnetic comb using
  pulse modulated spin maser},\ }\bibfield  {journal} {\bibinfo  {journal}
  {PHYSICAL REVIEW A}\ }\textbf {\bibinfo {volume} {114}},\ \href
  {https://doi.org/10.1103/f1sz-dtdx} {10.1103/f1sz-dtdx} (\bibinfo {year}
  {2026})\BibitemShut {NoStop}%
\end{thebibliography}
%

\end{document}